\documentclass[aps,pra,twocolumn,showpacs,floatfix,superscriptaddress,10pt]{revtex4-2}
\usepackage[colorlinks=true, citecolor=blue, urlcolor=blue ]{hyperref}
\usepackage[utf8]{inputenc}
\usepackage[T1]{fontenc}
\usepackage{times,epsfig,amssymb,amsfonts,amsmath,bm,subfigure,mathtools,amsthm,braket,soul,enumitem,xcolor,physics,graphics,graphicx,tikz}
\usepackage{bm}
\usepackage{braket}
\usepackage{graphicx}
\usepackage{xcolor}
\usepackage{orcidlink}

\usepackage[normalem]{ulem}

\begin{document}

\title{Mpemba-like acceleration of superradiant relaxation in cavity QED}

\author{Maksym Prodius \orcidlink{0009-0009-1858-882X}}
    \email{maksym.prodius@uj.edu.pl}
    \affiliation{Szko\l{}a Doktorska Nauk \'Scis\l{}ych i Przyrodniczych, Uniwersytet Jagiello\'nski, ulica Stanis\l{}awa \L{}ojasiewicza 11, PL-30-348 Krak\'ow, Poland}
 \affiliation{Instytut Fizyki Teoretycznej, Wydzia\l{} Fizyki, Astronomii i Informatyki Stosowanej, Uniwersytet Jagiello\'nski, \L{}ojasiewicza 11, PL-30-348 Krak\'ow, Poland} 

\author{Tanoy Kanti Konar\orcidlink{0000-0002-8188-0745}}
\email{tanoy.kanti.konar@uj.edu.pl}

 \affiliation{Instytut Fizyki Teoretycznej, Wydzia\l{} Fizyki, Astronomii i Informatyki Stosowanej, Uniwersytet Jagiello\'nski, \L{}ojasiewicza 11, PL-30-348 Krak\'ow, Poland}

\author{Jakub Zakrzewski \orcidlink{0000-0003-0998-9460}}
\email{jakub.zakrzewski@uj.edu.pl}
\affiliation{Instytut Fizyki Teoretycznej, Wydzia\l{} Fizyki, Astronomii i Informatyki Stosowanej, Uniwersytet Jagiello\'nski, \L{}ojasiewicza 11, PL-30-348 Krak\'ow, Poland} 
\affiliation{Mark Kac Complex Systems Research Center, Jagiellonian University in Krak\'ow, PL-30-348 Krak\'ow, Poland} 


\begin{abstract}
Driven-dissipative platforms remain central to the experimental realization of superradiance. Here, we investigate time-dependent driving as a resource for the optimal preparation of superradiant steady states. We argue that this problem can be addressed through the lens of accelerated relaxation by reducing the state's overlap with the slowest-decaying mode of the Liouvillian, much like in the Mpemba effect. Specifically, we show that for both mesoscopic atomic arrays inside a cavity and Bose-Einstein condensates (BECs), unified by a common driven-dissipative Dicke model, an appropriate ramp restores rapid superradiant relaxation in otherwise slow-relaxing regimes.

\end{abstract}

\maketitle

\section{Introduction}

The experimental realization of the superradiance phase transition of the Dicke model \cite{dicke1954, Hepp73, Wang73}, in which an ensemble of atoms and a light mode spontaneously develop a macroscopic coherent field, was a long-standing goal in the atomic physics community. It was quickly realized that in equilibrium it is out of reach: it requires light–matter couplings comparable to the atomic transition frequency, and for atoms minimally coupled to light it is forbidden altogether by a no-go theorem \cite{Rzazewski75, BialynickiBirula79}. To overcome this difficulty, one has to switch to an inherently non-equilibrium driven-dissipative setting \cite{Dimer07}. In a frame rotating with a pump laser, the effective frequencies are set by the detunings and the coupling by the pump power, which naturally solves the previous issue. Soon, the experimental realization of this idea was reported \cite{Baumann10}, where a lossy cavity was coupled to a BEC and driven by a laser \cite{Domokos02, Black03}. It was shown that the onset of superradiance is captured by the emergent open Dicke model, whose steady state (not the ground state) undergoes a transition \cite{Keeling10, Bhaseen12, Kirton18}. This triggered a line of new experiments and theoretical works on
different cavity-atom models as reviewed in \cite{Mivehvar21, Ritsch13}. {Complementarily, a growing number of experiments are exploring relatively small driven-dissipative systems inside optical cavities. Rather than probing superradiance in the thermodynamic limit, these setups investigate light-matter interactions on the mesoscopic scale \cite{Deist22,Yan23,Ho25,Ho26, Roschinski2026} using atomic arrays held by tweezers, often also incorporating coupling to Rydberg states \cite{DeSantis26,Xiang26}.
}

Recently, considerable attention has been devoted to accelerating the relaxation of open systems toward their steady states. Typically, such protocols are linked to the celebrated Mpemba effect \cite{Mpemba69}, in which an initially hotter system (farther from equilibrium) relaxes faster than a colder one. For example, in classical Markovian systems, asymptotic relaxation is governed by the overlap between the initial state and the slowest-decaying mode, and eliminating this overlap makes the approach to equilibrium exponentially faster~\cite{Lu17, Klich19}. For its quantum counterpart in Markovian open systems \cite{Nava19,chatterjee_prl_2023,chatterjee_pra_2024}, it is shown in~\cite{Carollo21,moroder_prl_2024} that a suitable unitary rotation of the initial state removes the excitation of the slowest Liouvillian mode and exponentially accelerates the approach to stationarity. {This can be utilized, among other applications, for fast state preparation in quantum computing~\cite{summerPrx_2026,westhoff_pra_2025,Lejeune2026,Moroder2026} and other quantum technologies~\cite{Medina2024,mondal_pra_2026,Chattopadhyay_prl_2026,Sapui2026}.} Recently, a Pontus-Mpemba protocol has been introduced \cite{Nava25}. In this scheme, the challenging step of choosing an appropriate initial state is replaced by the evolution of the system with an auxiliary evolution operator, which should result in the suppression of the slowest mode. In principle, this two-step approach should lead to a faster relaxation than a simple evolution from the initial to the final state \cite{Nava25_2,Yu26, Longhi26, Peluso2026}.

In this work, we offer a new perspective on the preparation of superradiant steady states in driven-dissipative cavity-matter systems from the standpoint of the accelerated relaxation outlined in the previous paragraph. A suitable initial state can fully eliminate the slowest mode and substantially accelerate relaxation for the open Dicke model \cite{Carollo21}. Unfortunately, it is extremely hard to prepare such a fine-tuned starting point experimentally. We show that in regimes of slow relaxation, a suitable ramping of the atom-photon interaction strength is sufficient for an effective suppression of the slowest mode and realization of  optimal superradiant relaxation.

The ramp properties in cavity QED have been studied as a probe of dynamical critical behavior through the hysteresis that a ramp leaves behind \cite{Klinder15}. However, it has not been studied as a resource for reaching the true final steady state optimally. Since the final pump power determines the target steady state, all ramps lead to the same state and can be compared fairly. As in the Pontus–Mpemba protocol, every route starts from the same normal-phase state and the duration of the ramp is counted. The sudden quench is the direct route, while the ramp is a continuous version of the two-step protocol. 

In the following, we study two regimes: the finite-$N$ driven-dissipative Dicke model, which is of interest in the context of small mesoscopic atomic arrays in a cavity, for which the open Dicke model is solved numerically in the Lindblad treatment, and the mean-field regime of the same model, which arises in experiments with BECs.

{The paper is organized as follows. In Sec.~\ref{sec:model}, we outline the Dicke model that encompasses both physical regimes under study: atomic arrays inside a cavity and BECs. In Sec.~\ref{sec:atomic_arrays}, we present ramp-based accelerated superradiant relaxation, detailing the time-dependent mechanism in Sec.~\ref{sec:mechanism} and the impact of different ramp shapes in Sec.~\ref{sec:ramp_shape}. Finally, we extend this analysis to the mean-field counterpart of the model in Sec.~\ref{sec:meanfield} and conclude our results in Sec.~\ref{sec:conclusions}. }

\begin{figure*}
    \centering
    \includegraphics[width=\textwidth]{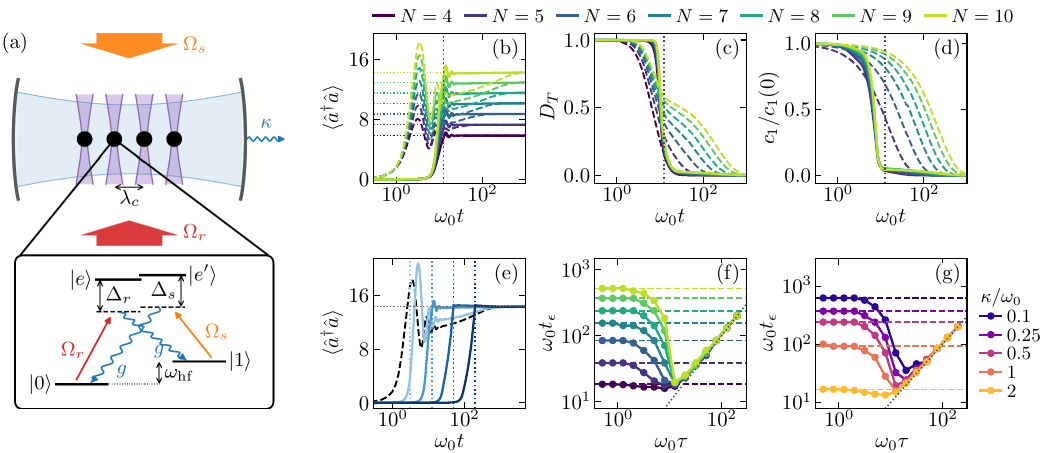}
    \caption{Atomic arrays: exact Lindblad dynamics for $\omega=1.2\,\omega_0$ and $g_F=1.5\,\omega_0$. (a)~Coupling scheme~\cite{Dimer07}: {A chain of $N$ atoms held by optical tweezers at the antinodes of the cavity field (characterized by wavelength $\lambda_c$), transversely pumped by two counter-propagating Raman beams with Rabi frequencies $\Omega_r$ and $\Omega_s$ and detunings $\Delta_r$ and $\Delta_s$. The cavity mode couples the transitions $\ket{1}\leftrightarrow\ket{e}$ and $\ket{0}\leftrightarrow\ket{e'}$, accompanied by the emission of a cavity photon. After standard simplifications, the hyperfine ground states (separated by frequency $\omega_{hf}$) form a collective spin of size $N/2$.} (b)--(d)~Photon number, trace distance to the steady state, and normalized slow-mode amplitude $c_1(t)/c_1(0)$ for $\kappa=0.5\,\omega_0$ and $N=4,\dots,10$ after a sudden quench (dashed) and a linear ramp with $\omega_0\tau=12.6$ (solid). (e)~Photon number for $N=10$ after the quench (dashed) and ramps of increasing duration (light to dark). (f), (g)~Settling time $t_\epsilon$ ($\epsilon=0.05$) measured from $D_T$ versus ramp duration for $\kappa=0.5\,\omega_0$ and $N=4,\dots,10$ (f), and for $N=8$ and several $\kappa$ (g); dashed: quench, dotted: $t_\epsilon=\tau$. Vertical dotted lines mark the end of the ramp.}
    \label{fig:arrays}
\end{figure*}

\section{The model}
\label{sec:model}

The onset of superradiance in both of the considered cases is effectively modeled by the paradigmatic Dicke model, which is written as
\begin{equation}
\hat H = \omega_0 \hat{S}_z + \omega\, \hat a^\dagger \hat a + \frac{g}{\sqrt N}\left(\hat a^\dagger + \hat a \right) \left(\hat{S}_+ + \hat{S}_-\right),
\label{eq:hamiltonian}
\end{equation}
where $\hat{S}_{\pm}\equiv \hat{S}_x\pm i\hat{S}_y$ and $ \hat{S}_{z}$ are collective spin operators of length $N/2$ describing the matter part of the system, $\hat{a}$ is the cavity mode of  frequency  $\omega$,  $g$ is the matter-cavity coupling, and $\omega_0 = 1$, the atomic frequency, sets the energy unit. 

We assume that the spontaneous decay of the matter part is much slower than the decay of the cavity field. Then, in the Markov approximation, the dynamics is described by the {Gorini - Kossakowski - Sudarshan - Lindblad (GKSL) master equation~\cite{breuer2002,rivas2012,nielsen2010}, given by
\begin{equation}
    \frac{d{\rho}}{dt} = \mathcal{L} {\rho} =  -i[\hat H,{\rho}] + \kappa\,\mathcal D[\hat a]{\rho}, \quad \mathcal D[\hat a]{\rho} = \hat a{\rho}\hat a^\dagger - \tfrac12\{\hat a^\dagger\hat a,{\rho}\},
    \label{eq:lindblad}
\end{equation}
where $\rho$ is the density matrix of the atoms and the cavity field and $\kappa$ is the dissipation constant of the cavity field. The dynamics is Markovian and the time evolution can be written as
\begin{equation}
    \lvert\rho(t)\rangle\!\rangle = e^{\mathcal{L} t} \lvert\rho_0\rangle\!\rangle,
    \label{eq:evol_rho}
\end{equation}
where $\lvert\rho_0\rangle\!\rangle$ is the vectorized initial state and $\mathcal{L}$ denotes the Liouvillian superoperator~\cite{landi_rmp_2022}. In the general case the solution for the evolved state is given by
\begin{equation}
\lvert{\rho(t)}\rangle\!\rangle = \lvert{\rho_{\mathrm{ss}}}\rangle\!\rangle + \sum_{k \neq {0}} c_k(t) \lvert R_k\rangle\!\rangle,
\label{eq:gen_sol}
\end{equation}
{where $\lvert\rho_{\mathrm{ss}}\rangle\!\rangle = \lim_{t \to \infty} \lvert\rho(t)\rangle\!\rangle$ is the steady state{,} and $R_k$ and $L_k$ denote the right and left eigenmatrices of $\mathcal{L}$~\cite{Gyamfi2020,landi_rmp_2022}, respectively, with corresponding eigenvalues $\lambda_k$ satisfying $\mathcal{L}^\dagger\lvert L_k\rangle\rangle=\lambda_k^*\lvert L_k\rangle\rangle$. The expansion coefficients, which serve as key quantities throughout this work, are given by
\begin{equation}
    c_k(t)=\Tr[L_k^{\dagger}\rho(t)],
    \label{eq:mode_overlap}
\end{equation}
which accounts {for} the overlap of the evolved state with the \(k\)-th mode of the Liouvillian superoperator.
}

We study the approach of the time-evolved state ${\rho}(t)$ to its true steady state ${\rho_{\mathrm{ss}}}$ (in the superradiant phase) starting from the initial normal-phase state $\rho_0$ either through the trace distance, 
\begin{equation} 
    D_{T}({\rho}(t), {\rho_{\mathrm{ss}}}) = \frac{1}{2} \left|\left|{\rho}(t) - {\rho_{\mathrm{ss}}}\right|\right |_1, 
    \label{eq:trace_dist}
\end{equation}
where \(\left |\left |M\right|\right|_1\equiv\mathrm{Tr} \sqrt{M^\dagger M}\) denotes the trace norm of \(M\)~\cite{nielsen2010} or the photon-number difference between the evolved state and the steady state
\begin{equation} 
      \Delta n({\rho}(t), {\rho_{\mathrm{ss}}}) = \left|\left<\hat{a}^{\dagger}\hat{a}\right>(t) -  \left<\hat{a}^{\dagger}\hat{a}\right>_{{\mathrm{ss}}}\right|,
      \label{eq:photon_diff}
\end{equation}
which is of direct interest for experiments with photon detection. 

In experiments, the matter-cavity coupling is effectively time-dependent, as it is proportional to the beam power, which is naturally varied in time. Thus, we study the following simplified protocol
\begin{equation}
     g(t) = g_I + (g_F - g_I) s(t / \tau), 
     \label{eq:ramp}
\end{equation}
where $g_I$ and $g_F$ are initial and final couplings, respectively, and $s(t / \tau)$ is a function that determines the shape of the ramp; it varies arbitrarily while remaining smaller than one for $t < \tau$, and equals one when \(t\ge \tau\).

We focus primarily on the ``good-cavity'' regime, where $\omega$ and $\kappa$ are comparable to $\omega_0$. In this regime, we identify a parameter window in which relaxation under the final Liouvillian $\mathcal{L}_F \equiv \mathcal{L}(g_F)$ is slow following a sudden quench ($\tau \to 0$). Within this window, we examine how the ramp duration $\tau$ and profile $s(t/\tau)$ affect the total time required to reach the final steady state and identify the protocols that minimize this time.

\section{Atomic arrays}
\label{sec:atomic_arrays}

We consider the physical realization of the small-$N$ (mesoscopic) open Dicke model, given in Eq.~(\ref{eq:lindblad}) in an array of tweezer-held atoms placed in a cavity transversely pumped by Raman beams, as sketched in Fig.~\ref{fig:arrays}(a). The role of the collective spin-$N/2$ is played by the sum of the induced spins of the individual atoms. For details of the coupling scheme, see Appendix\,\ref{app:coupling_scheme}. 

It is already known that in the finite-size open Dicke model, there is no sharp transition between the normal and superradiant regimes; instead, the crossover is smeared around the mean-field prediction. We numerically simulate the quench $\mathcal{L}_{F}$ evolution across such a crossover from the initial idealized normal-phase state $\ket{- N / 2} \otimes \ket{0}$ to the final steady state characterized by $\omega$, $\kappa$, and $g_F$ well above the mean-field superradiance threshold ($g_F / {g_{\mathrm{c}}^{\mathrm{MF}}} \approx 2.7$ for the considered parameters $\omega = 1.2 \omega_0, g_F = 1.5 \omega_0$ and $\kappa = 0.5 \omega_0$), for different chain sizes $N$. As shown in Fig.\,\ref{fig:arrays}(b) and (c), under a sudden quench (dashed lines), both the photon number and the trace distance exhibit relaxation toward the steady state, with the relaxation timescale increasing noticeably with system size.

{This behavior stems from a prominent overlap of the state with the slowest mode of \(\mathcal{L}_F\), i.e., the mode that relaxes most slowly. The slowest mode of a Markovian open system is mathematically defined as the eigenstate of $\mathcal{L}_{F}$ corresponding to the eigenvalue $\lambda_1$ with the largest nonzero real part. The relaxation time is generally governed by $1 / |{\mathrm{Re}}\lambda_1|$, which follows from the evolution of the expansion coefficients after a quench,
\begin{equation}
    c_k(t)=e^{\lambda_k t}c_k(0),
    \label{eq:mode_overlap_notime}
\end{equation}
where each mode evolves independently starting from its initial overlap $c_k(0)$.

In the simulated case, the evolution of $c_1(t)$ is plotted in Fig.\,\ref{fig:arrays}(d), again as dashed lines showing exponential ``slow'' decay described by Eq.~\eqref{eq:mode_overlap_notime} for $k=1$. In ~\cite{Carollo21}, it was shown that by manipulating $c_1(0)$ -- i.e., by suitably rotating the initial state -- one can fully remove the potentially slow-decaying contribution and accelerate relaxation. Unfortunately, constructing such an initial unitary rotation does not appear feasible within the current experimental toolbox of the platforms considered here. Instead, we note that the simple expression in Eq.~\eqref{eq:mode_overlap_notime} holds only for a time-independent quench, whereas for evolution under a time-dependent coupling, e.g., that described by Eq.~\eqref{eq:ramp}, the mode overlaps $c_k(t)$ follow more intricate coupled dynamics. Thus, by analogy with the Pontus-Mpemba protocol, one can treat the initial time-dependent evolution as a preparation step that can potentially suppress the slowest-decaying mode, resulting in faster subsequent relaxation than a quench from the same initial state.
}

We observe that for the same parameters with fixed initial and final configurations, if one traverses the crossover in a time-dependent fashion as in Eq.~(\ref{eq:ramp}), rather than performing a quench, rapid relaxation is indeed recovered. In Fig.\,\ref{fig:arrays}, we analyze the simplest case of a linear ramp of the coupling itself, $s(t / \tau) = \mathrm{min} (t / \tau, 1)$, with $g_I = 0$ to finite $g_F$ in the superradiant regime. In this case the formula simplifies to $g(t) = g_F \mathrm{min} (t / \tau, 1)$. Therefore, the only remaining characterizing parameter is the ramp duration $\tau$. 

In Fig.\,\ref{fig:arrays}(b--d), the solid curves correspond to such ramps with $\tau = 12.6 / \omega_0$, which we found to be optimal for the considered parameters. One immediately sees that $c_1(t)$ is very strongly suppressed at the end of the ramp (vertical {dotted} line) in a more or less system-size-independent fashion, which then translates into an accelerated decay of the trace distance in Fig.\,\ref{fig:arrays}(c) and rapid relaxation to the final steady-state photon number in Fig.\,\ref{fig:arrays}(b). 

Figure\,\ref{fig:arrays}(e) describes a single system size $N = 10$, where we plot the time evolution of the photon number for different ramp durations as colored solid curves versus the dashed black curve (quench), illustrating the impact of the ramp duration on the optimal approach to the steady-state value. This can be made more rigorous by analyzing the time needed for the trace distance (alternatively $\Delta n({\rho}(t), {\rho_{\mathrm{ss}}})$) to drop below a threshold value $\epsilon$, which we denote by $t_{\epsilon}$ and plot as a function of $\tau$ for different system sizes in Fig.\,\ref{fig:arrays}(f). For a given system size, a particular value of $\tau$ yields an advantage if the corresponding ramp value of $t_{\epsilon}$ lies below its quench value (dashed horizontal line). It is easy to see that starting from $N = 5$, even for relatively small $\tau$, an advantage over the quench appears, while starting from $\tau = 12.6 / \omega_{0}$, all of the curves collapse to nearly the same value, yielding optimal relaxation. After this point,  the relaxation time follows a simple linear behavior, $t_{\epsilon} = \tau$.

In Fig.\,\ref{fig:arrays}(g), we perform a similar analysis of $t_{\epsilon}$ versus $\tau$, now for a fixed system size and varying $\kappa$ in the considered near-resonant case $\omega = 1.2 \omega_0$. It is clear that a linear coupling ramp outperforms the quench up to $\kappa = 2 \omega_0$, while starting from $\kappa = 2 \omega_0$, there is little to no advantage. This indicates that with increasing dissipation, the magnitude of the slowest-mode eigenvalue grows and direct quench relaxation becomes fast enough that additional assistance is unnecessary.

In the following subsection \ref{sec:mechanism}, we explore the mechanism behind the observed time-dependent advantage, while in subsection \ref{sec:ramp_shape}, we examine the impact of different ramp shapes $s(t / \tau)$ on these results.

\subsection{Time-dependent accelerated relaxation} 
\label{sec:mechanism}

{In order to analyze the observed behavior of $c_1(t)$ in Fig.\,\ref{fig:arrays}(d), we must derive an expression for it under time-dependent Lindblad evolution. For any time-dependent coupling $g(t)$ approaching a fixed final value $g_F$, one can rewrite Eq.~(\ref{eq:lindblad}) in the following useful form
\begin{equation}
     \mathcal{L}[\rho(t)] = \mathcal{L}_F[\rho(t)] - i(g(t)-g_F)[\hat{V},\rho(t)],
\end{equation}
where $\hat{V} \equiv \frac{1}{\sqrt{N}}(\hat{a}+\hat{a}^\dagger)(\hat{S}_{-} + \hat{S}_{+}) = \frac{2}{\sqrt{N}}(\hat{a}+\hat{a}^\dagger)\hat{S}_x$.}

\begin{figure}
    \centering
    \includegraphics[width=\columnwidth]{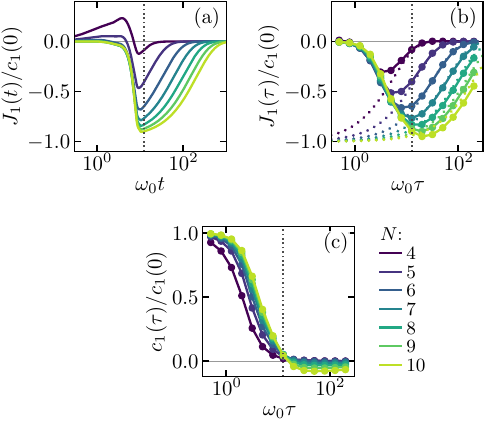}
    \caption{Source term of {Eqs.~}(\ref{eq:ramp_mode}) {and }(\ref{eq:source}) ($\omega=1.2\,\omega_0$, $\kappa=0.5\,\omega_0$, $g_F=1.5\,\omega_0$, linear ramp{; all quantities normalized by $c_1(0)$}).
    (a)~$J_1(t)$ for $\omega_0\tau=12.6$ (solid, exact dynamics); vertical line: $t=\tau$.
    (b)~$J_1(\tau)$ against the ramp duration (dots) and $J^{0}_1(\tau)$ Eq.~\eqref{eq:source0} (dotted curves); vertical line: $\omega_0\tau=12.6$. (c)~Difference $J_1(\tau) - J^{0}_1(\tau) = c_1(\tau)$.}
    \label{fig:ramp_mechanism}
\end{figure}

Now, by taking the time derivative of {Eq.~}(\ref{eq:mode_overlap}), we arrive at the following differential equation 
\begin{eqnarray}
    \dot{c}_k(t)&=&\Tr[L_{k}^\dagger \mathcal{L} [\rho(t)]]\nonumber\\ &=&\lambda_k c_k(t)+(g(t)-g_F)q_k(t),
    \label{eq:mode_evolution}
\end{eqnarray}
where we rewrote $q_k(t)=-i\Tr[L_k^\dagger[\hat{V},\rho(t)]]$. After integrating this equation, one gets the closed expression
\begin{equation}
    c_k(t)=e^{\lambda_k t}c_k(0)+ J_k(t),
    \label{eq:ramp_mode}
\end{equation}
where we defined the source term as
\begin{equation}
    J_k(t) = \int_0^t e^{-\lambda_k (u-t)}(g(u)-g_F)q_k(u)\dd u.
    \label{eq:source}
\end{equation}
{The full time-dependent expression in Eq.~(\ref{eq:ramp_mode}) comprises two contributions: one identical to Eq.~(\ref{eq:mode_overlap_notime}) and the source term in Eq.~(\ref{eq:source}). This additional term isolates the entire ramp contribution to the accelerated decay of $c_1(t)$ observed in Fig.~\ref{fig:arrays}(d) (see Appendix~\ref{app:accelerate} for more details). This demonstrates that the independent evolution of each mode in a sudden-quench scenario is modified here to coupled dynamics in which, in principle, all modes contribute.}

{In the parameter regime considered here, the slowest-decaying mode of $\mathcal{L}_F$ is isolated and has a real eigenvalue $\lambda_1 < 0$, so both $c_1(t)/c_1(0)$ and $J_1(t)/c_1(0)$ are real-valued.} On the one hand, Fig.~\ref{fig:ramp_mechanism}(a) shows the source-term contribution to the slowest-mode overlap during the dynamics for a linear ramp ($g_I = 0$) of duration $\tau = 12.6 / \omega_0$ across the system sizes considered previously. Early in the ramp, $J_1(t)$ remains close to zero, dropping rapidly to negative values only toward the end of the ramp (once the system traverses the superradiant crossover). This directly accounts for the accelerated suppression of the free slow decay of $c_1(t)$. For $t > \tau$, the behavior of the source term simplifies to the exponential decay of the value accumulated during the ramp, $J_k(t) = e^{\lambda_k (t-\tau)} J_k(\tau)$.

On the other hand, Fig.\,\ref{fig:ramp_mechanism}(b) provides a broader picture by plotting the source-term values at the end of the ramp, $J_1(\tau)$, as a function of the ramp duration $\tau$ (solid lines{ with dots}). It is clear that for all system sizes, fast ramps induce only a mild displacement of the mode overlap; for intermediate values of $\tau$, minima of $J_1(\tau)$ can be reached, while for very long $\tau$, the displacement again tends to zero. By demanding that the slowest-mode overlap vanishes at the end of the ramp, $c_1(\tau) = 0$, from Eq.~(\ref{eq:ramp_mode}) one obtains the expression 
\begin{equation}
    J^{0}_1(\tau) = - e^{\lambda_1 {\tau}}c_1(0)
    \label{eq:source0}
\end{equation}
for the source term that leads to immediate relaxation {at} $t = \tau$. These curves are plotted as dotted lines in Fig.\,\ref{fig:ramp_mechanism}(b). It is evident that for small $\tau$, $J^{0}_1(\tau)$ differs strongly from $J_1(\tau)$, while beyond $\omega_0 \tau \approx 10$, they begin to coincide closely. Thus, it is useful to examine the difference between these two quantities, which is simply the overlap with the slowest mode at the end of the ramp, $J_1(\tau) - J^{0}_1(\tau) = c_1(\tau)$. In Fig.\,\ref{fig:ramp_mechanism}(c), one can clearly see that for $c_1(\tau)$ a crossover occurs as a function of $\tau$, and the previously determined optimal duration of the linear ramp lies directly in the middle of this crossover.

We showed that sweeping across the transition in a time-dependent manner induces an additional contribution $J_1(t)$ to $c_1(t)$, which suppresses the final slow-mode overlap. For fast ramps, this source term is negligible, whereas very slow ramps circumvent fast relaxation by dragging out the dynamics themselves. Thus, the optimal ramp speed corresponds to the point at which the second process sets in, as identified in Fig.\,\ref{fig:ramp_mechanism}(c).

\subsection{Ramp shape}
\label{sec:ramp_shape}

\begin{figure}
    \centering
    \includegraphics[width=1.0\linewidth]{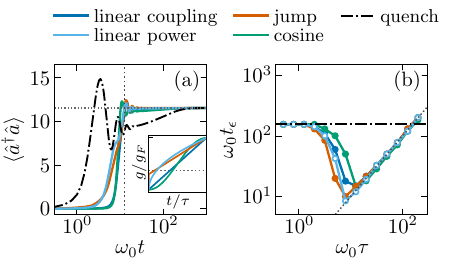}
    \caption{Different ramp shapes, $s(t / \tau)$, in the coupling from Eq.~(\ref{eq:ramp}). (a)~Photon number relaxation for $\tau = 12.6 / \omega_0$ and the ramp shapes indicated in the legend. The inset shows the functional forms of the corresponding time-dependent couplings, with the horizontal dashed line marking the mean-field superradiant critical value, ${g_{\mathrm{c}}^{\mathrm{MF}}}$, as a guide to the eye. (b)~Settling time $t_\epsilon$ ($\epsilon=0.05$) measured from photon number relaxation versus the ramp duration for the considered ramp shapes. All calculations are performed with $N=8$, {$\omega = 1.2\omega_0$, }$\kappa = 0.5 \omega_0$, and $g_F = 1.5 \omega_0$.}
    \label{fig:ramp_shapes}
\end{figure}

In addition to the linear ramp from $g_I = 0$ to a finite $g_F$, we perform a similar analysis for the following ramp profiles in Eq.\,(\ref{eq:ramp}): (i)~$s(t/\tau) = \frac{1}{2}[1 - \mathrm{cos}\,(\pi t / \tau)]$ for $t < \tau$ with $g_I = 0$ {(``cosine'')}, (ii)~$s(t/\tau) = \sqrt{\mathrm{min}(t / \tau, 1)}$ with $g_I = 0$ {(``linear power'')}, and (iii)~$s(t/\tau) = \mathrm{min}(t / \tau, 1)$ starting from $80 \%$ of the mean-field critical coupling, $g_I = 0.8 \, {g_{\mathrm{c}}^{\mathrm{MF}}}$ {(``jump'')}. All of these ramp profiles are shown in the inset of Fig.\,\ref{fig:ramp_shapes}(a).

First, in Fig.\,\ref{fig:ramp_shapes}(a), we plot the relaxation of the photon number for all of the ramp profiles described above (along with the linear ramp) versus a sudden quench at the previously determined optimal linear ramp duration, $\tau = 12.6 / \omega_0$, for the parameters $\omega = 1.2 \omega_0$, $\kappa = 0.5 \omega_0$, and $g_F = 1.5 \omega_0$. While some of the ramped evolutions differ slightly at early times, they all relax almost immediately once the ramp finishes. Second, different ramp shapes may yield a distinct optimal duration $\tau$. Thus, in Fig.\,\ref{fig:ramp_shapes}(b), we perform a similar scan of the settling time as in Fig.\,\ref{fig:arrays}(f) and (g). Although the settling time exhibits a modest dependence on the ramp profile across different values of $\tau$, these variations remain small compared with the timescale of sudden-quench relaxation. Therefore, we conclude that the specific functional shape of the ramp plays mostly a residual role in accelerating superradiant relaxation, whereas the ramp duration $\tau$ serves as the primary control parameter.

\section{Bose-Einstein condensate}
\label{sec:meanfield}

\begin{figure}[t]
    \centering
    \includegraphics[width=1.0\linewidth]{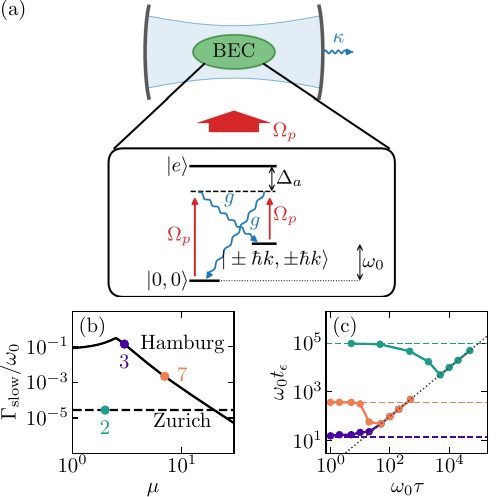}
    \caption{{(a)~}Coupling scheme {for a }BEC inside {a }cavity. (b)~Damping ${\Gamma_{\mathrm{slow}}}$ of the soft mode of the superradiant fixed point as a function of the final pump $\mu=(g_F/{g_{\mathrm{c}}^{\mathrm{MF}}})^2$ for
    Hamburg ($\omega=2.5\,\omega_0$, $\kappa=1.25\,\omega_0$; solid) and Zurich ($\omega=2500\,\omega_0$, $\kappa=350\,\omega_0$; dashed);
    (c)~Settling time $t_\epsilon$ of the Dicke model ($\epsilon=0.05$: first time after which $|n/{n_{\mathrm{ss}}}-1|<\epsilon$ for the rest of the window, {$n_{\mathrm{ss}}=\langle\hat{a}^\dagger\hat{a}\rangle_{\mathrm{ss}}$} the photon number of the fixed point)
    versus the ramp duration $\tau$; dashed: sudden quench; dotted: $t_\epsilon=\tau$.}
    \label{fig:coupling_scheme_bec}
\end{figure}

\begin{figure}
    \centering
    \includegraphics[width=1.0\linewidth]{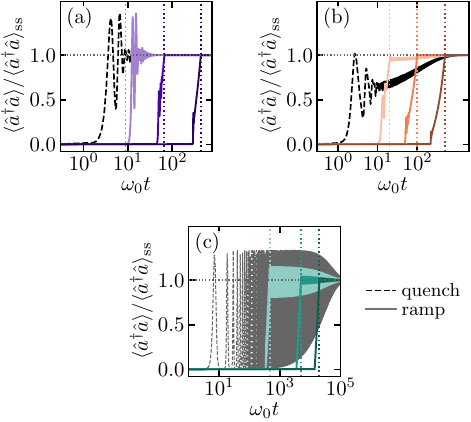}
    \caption{Mean-field Dicke relaxation dynamics. Time evolution of the photon number (normalized to its steady-state value) for a sudden quench and three representative ramp durations (indicated by vertical dotted lines of the corresponding color): (a)~``good-cavity'' regime ($\omega=2.5\,\omega_0$, $\kappa=1.25\,\omega_0$) with $\mu = 3$, (b)~``good-cavity'' regime ($\omega=2.5\,\omega_0$, $\kappa=1.25\,\omega_0$) with $\mu = 7$, and (c)~``bad-cavity'' regime ($\omega=2500\,\omega_0$, $\kappa=350\,\omega_0$) with $\mu = 2$. The color scheme of the curves matches that of Fig.\,\ref{fig:coupling_scheme_bec}(b,c). The steady-state photon numbers, $\left<\hat{a}^{\dagger}\hat{a} \right>_{{\mathrm{ss}}}$, reached in each panel are (a)~$2.7 \times 10^{4}$, (b)~$6.9 \times 10^{4}$, and (c)~$15$, with $N = 10^5$ throughout.}
    \label{fig:bec_dynamics}
\end{figure}

In the case of a transversely pumped BEC inside an optical cavity, the zero-momentum atomic ground state, $\ket{0, 0}$, is effectively coupled to the symmetric momentum superposition $\ket{\pm \hbar k, \pm \hbar k}$ --- see Fig.\,\ref{fig:coupling_scheme_bec}(a). The induced dynamics of such an effective two-level system is once again described by the driven-dissipative Dicke model in Eq.~(\ref{eq:hamiltonian}) \cite{Dimer07, Baumann10}. Here, however, the collective spin of length $N/2$ is formed by the entire BEC cloud, allowing one to treat it as a mean-field problem. Thus, in this section, we revisit the mean-field regime of this model in light of our discussion from the previous section. 

In such a situation, the problem reduces to solving the set of semiclassical equations derived from the open-system description Eq.~(\ref{eq:hamiltonian}) and Eq.~(\ref{eq:lindblad}), which are given as
\begin{equation}
\begin{aligned}
    \dot a&=-(\kappa / 2+i\omega)\,a- \frac{2ig}{\sqrt{N}}\,S_x,\\
    \dot S_x&=-\omega_0 S_y,\quad \dot S_y =\omega_0 S_x-\frac{4g}{\sqrt{N}}\,a_1S_z,\\  \dot S_z&=\frac{4g}{\sqrt{N}}\,a_1S_y,
\end{aligned}
\label{eq:semiclassical}
\end{equation}
where now $S_{x,y,z} = \langle  \hat{S}_{x,y,z}\rangle$ and $a = \left< \hat{a} \right> = a_1 + i a_2$. It is well known \cite{Dimer07} that the normal-phase fixed point, $S_z = - N / 2, a = 0$, exists for any value of the coupling $g$, while above the critical coupling, ${g_{\mathrm{c}}^{\mathrm{MF}}} = \sqrt{\frac{\omega_0(\omega^2 + (\kappa/2)^2)}{4 \omega}}$, two superradiant fixed-point solutions appear: $S_z = -\frac{N}{2\mu}, S_x = \pm \frac{N}{2} \sqrt{1 - \mu^{-2}}$, where we define $\mu \equiv (g_F / {g_{\mathrm{c}}^{\mathrm{MF}}})^2$.

Performing a stability analysis of these equations around the superradiant fixed point, one arrives at the characteristic equation \cite{Bhaseen12}
\begin{equation}
    \big[(\eta+i\kappa / 2)^2-\omega^2\big]\big(\eta^2-\omega_0^2\mu^2\big)=\omega_0^2(\omega^2+(\kappa/2)^2).
    \label{eq:char_sr}
\end{equation}
The roots of this equation with the smallest imaginary part, $\eta = \pm \Omega_{\textrm{slow}}- i \Gamma_{\textrm{slow}}$, govern the superradiant relaxation, playing the same role as the slowest-decaying mode in the exact Lindblad treatment. In particular, $\Gamma_{\textrm{slow}}$ is the relaxation rate, and its inverse sets the relaxation timescale of a corresponding quench. 

In Fig.\,\ref{fig:coupling_scheme_bec}(b), we plot the numerically obtained relaxation rates for the two representative cases that we examine in this section as a function of $\mu$: the ``bad-cavity'' dispersive regime, $\omega = 2500 \, \omega_0$ and $\kappa = 350 \,\omega_0$, explored in the Zurich experiments \cite{Baumann10, Baumann11, Brennecke13, Mottl12, Landig15, Dogra19, Ferri21} (dashed black curve), and the ``good-cavity'' recoil-resolved regime, $\omega = 2.5 \,\omega_0$ and $\kappa = 1.25 \,\omega_0$, studied in the Hamburg experiments \cite{Klinder15, Kessler14, Kessler21, Kongkhambut22, Bolian25} (solid black curve). Notice that the second parameter regime is analogous to the one studied in the mesoscopic case in Sec.\,\ref{sec:atomic_arrays}, while {the }Zurich parameters in {the }small-$N$ open Dicke model {do} not lead to superradiance. 

In the Zurich case, one observes that as a function of $\mu$, the slowest decay rate remains nearly constant; to first order, $\Gamma_{\textrm{slow}}\approx \frac{\kappa \omega_0^2}{2 (\omega^2+ \kappa^2 / 4)}$ \cite{Keeling10}, which is independent of $\mu$. This indicates that for any final pump strength, the relaxation time remains nearly constant. On the other hand, in the Hamburg recoil-resolved case, the situation is markedly different, as the final pump strength strongly controls $\Gamma_{\textrm{slow}}$. From the solid curve in Fig.\,\ref{fig:coupling_scheme_bec}(b), one immediately observes that for small $\mu$, $\Gamma_{\textrm{slow}}$ is relatively large, whereas going deeper into the superradiant phase considerably decreases it, providing a pronounced cusp, which corresponds to the resonance condition in Eq.~(\ref{eq:char_sr}), where the maximum possible value $\Gamma_{\textrm{slow}}= \kappa / 4$ is reached at ${\mu = \omega/\omega_0}$. This value, in principle, yields the fastest-relaxing quench for a given detuning and dissipation rate.

We now return to our ramp analysis. For the Hamburg parameter regime, we consider two final pump values (in units of $\mu$), $\mu = 3$ and $7$, whereas for the Zurich case, a single value, $\mu = 2$, suffices. These points are highlighted in Fig.\,\ref{fig:coupling_scheme_bec}(b). In all cases, we initialize the system in the normal state with a small random displacement along the $S_x$ direction to break parity symmetry, with the remaining atomic polarization along $S_z$ and the cavity field in the vacuum state. We numerically solve the semiclassical differential equations~(\ref{eq:semiclassical}) with the time-dependent coupling from Eq.~(\ref{eq:ramp}), assuming $g_I = 0$ and a linear ramp $s(t / \tau) = \mathrm{min} (t / \tau, 1)$. The relaxation dynamics are studied via Eq.~(\ref{eq:photon_diff}), where the steady-state photon number in the superradiant phase is known exactly: $\left<\hat{a}^{\dagger} \hat{a}\right>_{{\mathrm{ss}}}= |a|^2_{{\mathrm{ss}}}= \frac{\omega_0 N }{4\omega} \left( \mu - \frac{1}{\mu}\right)$.

In Fig.\,\ref{fig:coupling_scheme_bec}(c), we plot the relaxation times extracted from the photon number for the three considered cases as a function of the ramp duration, comparing them with the corresponding quench relaxation times (dashed horizontal lines). Unsurprisingly, for $\mu = 3$ in the Hamburg regime, ramping the coupling offers no advantage, as the quench itself relaxes rapidly, whereas for the two remaining cases, a window of advantageous ramp durations is clearly visible. Nevertheless, it is instructive to examine the relaxation dynamics more closely.

In Fig.\,\ref{fig:bec_dynamics}, the photon-number relaxation (normalized to the steady-state value) for the three discussed cases is shown for a quench and three representative values of the ramp duration. On the one hand, panels (a) and (b) in the top row clearly illustrate the contrast between fast and slow quench relaxation, with the overall behavior closely resembling that observed in Fig.\,\ref{fig:arrays}. As was already evident in Fig.\,\ref{fig:coupling_scheme_bec}(c) and is confirmed here, for $\tau \gtrsim 20 / \omega_0$, the ramped protocol for $\mu = 7$ exhibits accelerated relaxation. On the other hand, panel (c) for the Zurich case reveals a qualitatively different picture. One immediately sees that the direct-quench relaxation consists primarily of the damping of oscillations around the steady-state value, rather than the relaxation of the mean as in the previous cases. {Similar behavior in this regime of the model was reported in ~\cite{Keeling10}. There, the authors identified critical slowing down \cite{Hohenberg77} for $\kappa \rightarrow \infty$, accompanied by oscillations of the atomic subsystem and, consequently, the photonic field, as the cavity photons adiabatically follow the BEC in the ``bad-cavity'' regime. Here, a rather large detuning suppresses the relaxation rate, $\Gamma_{\textrm{slow}}\propto \kappa \omega_0^2/ \omega^2 \rightarrow 0$, while still inducing similar oscillatory behavior. Accordingly, time-dependent ramps in Fig.\,\ref{fig:bec_dynamics}(c) suppress these oscillations, yielding a faster approach to a state with substantially weaker residual oscillations.}

\section{Conclusions}
\label{sec:conclusions}

The driven-dissipative setting is crucial for the experimental realization of superradiance. Motivated by this, we analyzed how driving can accelerate relaxation toward superradiant steady states. In other words, we showed that driving itself can be viewed as a resource for achieving optimal relaxation in such systems.

We investigated two regimes of the open Dicke model: the small-$N$ regime, which can be realized experimentally using mesoscopic arrays inside an optical cavity, and the mean-field large-$N$ regime, which arises in experiments with BECs. In the former, we showed that in the ``good-cavity'' regime with slow quench relaxation, one can suppress the overlap of the evolved density matrix with the slowest-decaying mode at the end of the ramp by tuning the ramp speed. We argue that the specific shape of the ramp plays only a residual role, whereas the time-dependent mechanism itself is key. Sweeping dynamically across the transition induces a source term that suppresses this overlap. If the ramp is too fast, this source term is negligible and hardly affects the relaxation; conversely, for slow ramps, the benefit of suppressing the slowest mode is offset because the slow ramp itself prolongs the overall relaxation. It is therefore essential to identify a sweet spot for the ramp duration. We show that this optimal $\tau$ corresponds to the point at which the source term starts approaching the value that yields immediate relaxation after the end of the ramp. 
 
In the latter, we demonstrated that in the ``good-cavity'' setting, there is also a parameter window exhibiting slow quench relaxation, and that a ramp of appropriate duration can similarly accelerate the dynamics. Additionally, we analyzed the ``bad-cavity'' regime, where we showed that {emerging oscillations} can also be suppressed via an optimal time-dependent sweep across the transition. For a BEC coupled to a cavity, the Dicke model serves only as a minimal description. A more accurate, albeit computationally demanding, treatment stems from solving the Gross-Pitaevskii equations on a finite spatial grid \cite{Fiorini24}, which we leave for future investigation.

\acknowledgments
This research was carried out and financed within the framework of the second Swiss Contribution MAPS (Grant No.~230870). 

The authors acknowledge the use of generative AI (Anthropic Claude Opus 5.5 and Google Gemini) for assistance with writing, coding, and verifying analytical derivations. All AI-generated content has been reviewed and validated by the authors, who take full responsibility for the final work.

\appendix
\section{Atomic array coupling scheme}
\label{app:coupling_scheme}

Following the seminal work~\cite{Dimer07}, we consider a pair of counterpropagating Raman beams that couple the two hyperfine ground states of each atom, $\ket{0}$ and $\ket{1}$, to the excited states $\ket{e}$ and $\ket{e'}$, respectively, with Rabi frequencies $\Omega_r$ and $\Omega_s$ and detunings $\Delta_r$ and $\Delta_s$. The cavity mode couples the transitions $\ket{1}\leftrightarrow\ket{e}$ and $\ket{0}\leftrightarrow\ket{e'}$ accompanied by the emission of a cavity photon. In a frame rotating with the pumps, and after the adiabatic elimination of the excited levels $\ket{e}$ and $\ket{e'}$, the effective atom--light Hamiltonian reads
\begin{align}
\hat H_{\mathrm{eff}} ={}& \omega\,\hat a^\dagger\hat a
 +\sum_j\omega_0\,|1\rangle\langle 1|_j \nonumber\\
&+\sum_j\frac{|\Omega_{r,j}|^2}{4\Delta_r}\,|0\rangle\langle 0|_j
 +\sum_j\frac{|\Omega_{s,j}|^2}{4\Delta_s}\,|1\rangle\langle 1|_j \nonumber\\
&+\sum_j u_j^2\,\hat a^\dagger\hat a\,\Big(\frac{g_r^2}{\Delta_r}\,|1\rangle\langle 1|_j
 +\frac{g_s^2}{\Delta_s}\,|0\rangle\langle 0|_j\Big) \nonumber\\
&+\sum_j u_j\Big(\frac{g_r\Omega_{r,j}}{2\Delta_r}\,\hat a^\dagger\hat\sigma^+_j+\mathrm{h.c.}\Big) \nonumber\\
&+\sum_j u_j\Big(\frac{g_s\Omega_{s,j}}{2\Delta_s}\,\hat a^\dagger\hat\sigma^-_j+\mathrm{h.c.}\Big),
\label{eq:Heff}
\end{align}
where $\omega_0$ is the level splitting of the two ground states in the rotating frame, $\omega$ is the cavity detuning, and $u_j = u(\mathbf r_j)$ is the value of the cavity standing-wave mode function at the position $\mathbf r_j$ of site $j$ of the array. $\Omega_{r,j}$ and $\Omega_{s,j}$ are the Rabi frequencies at site $j$, including the phases $e^{i\mathbf k_{r,s}\cdot\mathbf r_j}$ of the pumps. We defined $\hat{\sigma}^+_j = |1\rangle\langle 0|_j$ and $\hat{\sigma}^-_j = |0\rangle\langle 1|_j$, while $g_r$ and $g_s$ are the single-atom cavity coupling strengths on the transitions $\ket{1}\leftrightarrow\ket{e}$ and $\ket{0}\leftrightarrow\ket{e'}$. 

For counterpropagating pumps, the phases $e^{i\mathbf k_{r,s}\cdot\mathbf r_j}$ are removed for arbitrary atom positions by the local gauge transformation $\hat\sigma^\pm_j\to e^{\mp i\mathbf k_r\cdot\mathbf r_j}\hat\sigma^\pm_j$. Assuming in addition that the profiles of the Raman beams are uniform across the whole array, $|\Omega_{s(r), j}| = |\Omega_{s(r)}| $, the atom--cavity terms still have a site dependence through $u_j$, which puts a constraint on the tweezer positions with respect to the cavity mode. We place the atoms at the antinodes of the cavity field, where $u_j=\pm1$ (the sign is removed by $\hat\sigma^\pm_j\to-\hat\sigma^\pm_j$). If, moreover, $g_r^2/\Delta_r = g_s^2/\Delta_s$, the dispersive term reduces to a constant shift of the cavity frequency, which we absorb into $\omega$, and choosing $g_r\Omega_r/\Delta_r = g_s\Omega_s/\Delta_s$, both conditions together cancel the differential light shift of the two ground states.
Finally, the Hamiltonian part of the collective dynamics is described by the isotropic Dicke model in Eq.~(\ref{eq:hamiltonian}). Now $\hat{S}_{\pm} = \sum_j \hat{\sigma}_j^{\pm}$ and $\hat{S}_{z} = \frac{1}{2}\sum_j \hat{\sigma}_j^{z}$ are the collective spin operators of the full array of $N$ atoms.

\section{Time-dependent accelerated relaxation}
\label{app:accelerate}

{As in subsection \ref{sec:mechanism} we consider a linear ramp of the atom-cavity coupling from $g_I$ to $g_F$ over a duration $\tau$, followed by evolution at fixed coupling $g_F$.
The Hamiltonian in Eq.~\eqref{eq:hamiltonian} can be divided into two parts, which are given by 
\begin{equation}
\hat H(t)=\hat H_0+g(t)\hat V,
\end{equation}
where \(\hat H_0=\omega_0\hat S_z+\omega\hat a^\dagger\hat a\) and \(\hat V=\frac{2}{\sqrt N}(\hat a+\hat a^\dagger)\hat S_x\). Due to the spontaneous decay of the cavity field, {the }total system evolve{s} via {the }GKSL master equation{,} which is given by
\begin{equation}
\frac{d}{dt}\lvert\rho(t)\rangle\rangle =\mathcal L(t)\lvert\rho(t)\rangle\rangle,
\label{eq:evolution}
\end{equation}
where {the }equation is presented in vectorized form. Since the cavity loss rate $\kappa$ is fixed, the time dependence of \(\mathcal L(t)\) enters entirely through \(g(t)\). Defining the final Liouvillian as \(\mathcal L_F=\mathcal L(g_F)\), we therefore write
\begin{equation}
\mathcal L(t)=\mathcal L_F+[g(t)-g_F]\mathcal B, \quad  \mathcal B X=-i[\hat V,X].
\label{eq:final_lind}
\end{equation}
These expressions apply to arbitrary $g_I$, including $g_I=0$ as used in our simulations. During the ramp, the propagator is \(\mathcal T\exp[\int_0^t\mathcal L(u)\,du]\), since the generators at different times generally do not commute and the state at any arbitrary time cannot be {written} as in Eq.~\eqref{eq:gen_sol}.

To determine how the ramp prepares the state that subsequently relaxes under \(\mathcal L_F\), we first expand $\rho(t)$ in the instantaneous modes of \(\mathcal L(t)\). On intervals where the Liouvillian admits a differentiable, complete biorthogonal eigenbasis, its right and left eigenoperators satisfy
\begin{align}
\mathcal L(t)\lvert R_\alpha(t)\rangle\rangle &=\lambda_\alpha(t)\lvert R_\alpha(t)\rangle\rangle,\\ \langle\langle L_\alpha(t)\rvert\mathcal L(t) &=\lambda_\alpha(t)\langle\langle L_\alpha(t)\rvert,
\end{align}
with \(\langle\langle L_\alpha(t)|R_\beta(t)\rangle\!\rangle =\operatorname{Tr}[L_\alpha^\dagger(t)R_\beta(t)] =\delta_{\alpha\beta}\). Substituting \(\lvert\rho(t)\rangle\rangle =\sum_\beta b_\beta(t)\lvert R_\beta(t)\rangle\rangle\) into Eq.~\eqref{eq:evolution} gives
\begin{equation}
\dot b_\alpha(t) =\lambda_\alpha(t)b_\alpha(t) -\sum_\beta A_{\alpha\beta}(t)b_\beta(t),
\label{eq:inst_mod}
\end{equation}
where \(A_{\alpha\beta}(t) =\langle\langle L_\alpha(t)|\dot R_\beta(t)\rangle\rangle\). For $\lambda_\alpha(t)\neq\lambda_\beta(t)$, differentiating the right-eigenoperator equation and using \(\partial_g\mathcal{L}=\mathcal{B}\) yields
\begin{equation}
A_{\alpha\beta}(t) =\dot g(t) \frac{\langle\langle L_\alpha(t)|\mathcal{B} |R_\beta(t)\rangle\rangle} {\lambda_\beta(t)-\lambda_\alpha(t)} .
\label{eq:nonad_coup}
\end{equation}
The diagonal terms $A_{\alpha\alpha}$ can be set to zero by a parallel-transport choice of normalization. At a given coupling $g$, the off-diagonal terms scale with the ramp speed $\dot g=(g_F-g_I)/\tau$, provided the modes remain regular and their eigenvalues are separated. Such evolution {shows} that the independent evolution of each mode is lost and the evolution of a single mode is controlled by the other modes.

After the ramp, relaxation is governed by the modes of $\mathcal{L}_F$, which is time independent. Let $L_1$ denote the left eigenoperator of the slowest-decaying mode of \(\mathcal{L}_{F}\), i.e., $\mathcal{L}_F^\dagger L_1=\lambda_1^*L_1$ and $\Delta_1=-\text{Re}\lambda_1>0$. To follow the preparation of this mode during the ramp, we project the instantaneous expansion onto $L_1$, given by
\begin{equation}
c_1(t) \equiv\Tr[(L_1)^\dagger\rho(t)] =\sum_\beta M_{1\beta}(t)b_\beta(t),
\label{eq:inst_final}
\end{equation}
where \(M_{1\beta}(t) =\langle\langle L_1|R_\beta(t)\rangle\rangle\). During the ramp, several instantaneous modes may project onto $L_1$, but at $t=\tau$, the instantaneous and final eigenbases coincide. With consistent labeling and normalization, $M_{1\beta}(\tau)=\delta_{1\beta}$ and hence $c_1(\tau)=b_1(\tau)$.

Differentiating Eq.~\eqref{eq:inst_final} connects the two descriptions:
\begin{align}
\dot c_1(t) &=\sum_\beta\left[ \dot M_{1\beta}(t)b_\beta(t) +M_{1\beta}(t)\dot b_\beta(t)\right]\nonumber\\ &=\sum_\beta\lambda_\beta(t)M_{1\beta}(t)b_\beta(t),
\label{eq:proj_dyn}
\end{align}
where we use \(\dot M_{1\beta}=\sum_\alpha M_{1\alpha}A_{\alpha\beta}\) and incorporate this expression in Eq.~\eqref{eq:inst_mod}. The explicit terms proportional to $A_{\alpha\beta}$ cancel because
the projection is taken onto a fixed eigenoperator. Their influence is retained through the instantaneous amplitudes $b_\beta(t)$.

To isolate the contribution of the ramp, we take the matrix element of Eq.~\eqref{eq:final_lind} between $\langle\langle L_1|$ and $|R_\beta(t)\rangle\rangle$, which gives
\begin{equation}
[\lambda_\beta(t)-\lambda_1]M_{1\beta}(t) =[g(t)-g_F] \langle\langle L_1|\mathcal{B}|R_\beta(t)\rangle\rangle .
\label{eq:basis_conn}
\end{equation}
Substitution into Eq.~\eqref{eq:proj_dyn} yields the exact evolution equation for the final slow-mode amplitude, given as
\begin{align}
\dot c_1(t) &=\lambda_1c_1(t)+[g(t)-g_F]q_1(t),
    \label{eq:final_mode}
\end{align}
where \(q_1(t)=\sum_\beta b_\beta(t) \langle\langle L_1|\mathcal B|R_\beta(t)\rangle\rangle =-i\text{Tr}\left[ (L_1)^\dagger[\hat V,\rho(t)] \right]\), which identifies how the other instantaneous modes enter \(c_1(t)\). The coefficient \(b_\beta(t)\) specifies the amplitude of each mode, while the matrix element of \(\mathcal{B}\) specifies how the interaction acting on that mode projects onto \(L_1\). The sum includes the instantaneous stationary mode as well as the decaying modes. Equivalently, in the fixed final eigenbasis, the same quantity reads
\begin{equation}
q_1(t)=\sum_\beta B_{1\beta}^F c_\beta(t),
    \label{eq:q1_mode}
\end{equation}
with \(B_{1\beta}^F =\langle\langle L_1|\mathcal B|R_\beta^F\rangle\rangle\) and \(c_\beta(t)=\langle\langle L_\beta^F|\rho(t)\rangle\rangle \). In this representation, the terms in $q_1(t)$ arise from the final stationary state, the slow mode itself, and the other decaying modes.

The accumulated contribution of these modes determines the amplitude at the end of the ramp. Multiplying Eq.~\eqref{eq:final_mode} by $e^{-\lambda_1t}$ and integrating from $0$ to $\tau$ gives
\begin{equation}
c_1(\tau)=e^{\lambda_1\tau} \left[ c_1(0)+\int_0^\tau e^{-\lambda_1u}(g(u)-g_F)q_1(u)\dd u \right],
    \label{eq:overlap_tau}
\end{equation}
where we denote the second term on the right-hand side as the source term. This scalar identity holds for any ramp duration. The time ordering of the full evolution is contained in $\rho(u)$ entering $q_1(u)$. The integral quantifies the extent to which the contributions accumulated during the ramp cancel or reinforce $c_1(0)$.

For a sudden quench from the same initial state to $g_F$ at $t=0$, the slow-mode amplitude is $c_1^Q(t)=e^{\lambda_1t}c_1(0)$. For the ramp, it evolves as $c_1^R(t)=e^{\lambda_1(t-\tau)}c_1(\tau)$ for $t\geq\tau$. Comparing the two protocols at equal elapsed time and assuming $c_1(0)\neq0$, we find
\begin{equation}
\mathcal{R}_1(\tau) \equiv\frac{|c_1^R(t)|}{|c_1^Q(t)|} =e^{\Delta_1\tau}\frac{|c_1(\tau)|}{|c_1(0)|}.
\label{eq:slow_mode_ratio}
\end{equation}
The factor $e^{\Delta_1\tau}$ accounts for the decay under the quench during the preparation time $\tau$. Thus, the ramp yields a smaller slow-mode amplitude at equal elapsed time if and only if
\begin{equation}
    |c_1(\tau)|<e^{-\Delta_1\tau}|c_1(0)|.
    \label{eq:ramp_advantage}
\end{equation}
This criterion applies at any ramp speed. Finally, consider the trace distance to the final steady state,
$D(t)=\frac{1}{2}\|\rho(t)-\rho_{\mathrm{ss}}^F\|_1$.
When the same isolated mode with a real eigenvalue dominates the late-time dynamics of both protocols,
\begin{equation}
    D(t)\simeq\frac{1}{2}|c_1(t)|\|R_1^F\|_1,
    \qquad
    \frac{D^R(t)}{D^Q(t)}\simeq\mathcal R_1(\tau).
\end{equation}
Under this condition, $\mathcal R_1(\tau)<1$ predicts a shorter relaxation time for any trace-distance threshold reached by both protocols after the ramp and within the single-mode regime. For thresholds reached earlier, the remaining modes can contribute appreciably to the relaxation time. A similar mechanism is observed in Fig.~\ref{fig:ramp_mechanism}(b) with the source term which captures the same essence of \(\mathcal{R}_1(\tau)\).

\bibliography{refs}

@article{Dicke1954,
  title = {Coherence in Spontaneous Radiation Processes},
  author = {{Dicke}, R. H.},
  journal = {Phys. Rev.},
  volume = {93},
  issue = {1},
  pages = {99--110},
  numpages = {0},
  year = {1954},
  month = {Jan},
  publisher = {American Physical Society},
  doi = {10.1103/PhysRev.93.99},
  url = {https://link.aps.org/doi/10.1103/PhysRev.93.99}
}

@article{Black03,
  title = {Observation of Collective Friction Forces due to Spatial Self-Organization of Atoms: From {Rayleigh} to {Bragg} Scattering},
  author = {Black, Adam T. and Chan, Hilton W. and Vuleti\ifmmode \acute{c}\else \'{c}\fi{}, Vladan},
  journal = {Phys. Rev. Lett.},
  volume = {91},
  issue = {20},
  pages = {203001},
  numpages = {4},
  year = {2003},
  month = {Nov},
  publisher = {American Physical Society},
  doi = {10.1103/PhysRevLett.91.203001},
  url = {https://link.aps.org/doi/10.1103/PhysRevLett.91.203001}
}

@article{Baumann10,
   title={{{Dicke}} quantum phase transition with a superfluid gas in an optical cavity},
   volume={464},
   ISSN={1476-4687},
   url={http://dx.doi.org/10.1038/nature09009},
   DOI={10.1038/nature09009},
   number={7293},
   journal={Nature},
   publisher={Springer Science and Business Media LLC},
   author={Baumann, Kristian and Guerlin, Christine and Brennecke, Ferdinand and Esslinger, Tilman},
   year={2010},
   month=Apr, pages={1301–1306} }

@article{Baumann11,
  title = {Exploring Symmetry Breaking at the {{Dicke}} Quantum Phase Transition},
  author = {Baumann, K. and Mottl, R. and Brennecke, F. and Esslinger, T.},
  journal = {Phys. Rev. Lett.},
  volume = {107},
  issue = {14},
  pages = {140402},
  numpages = {5},
  year = {2011},
  month = {Sep},
  publisher = {American Physical Society},
  doi = {10.1103/PhysRevLett.107.140402},
  url = {https://link.aps.org/doi/10.1103/PhysRevLett.107.140402}
}

@article{BialynickiBirula79,
  title = {No-go theorem concerning the superradiant phase transition in atomic systems},
  author = {Bialynicki-Birula, Iwo and Rza{\ifmmode \mbox{\c{}}\else \c{}\fi{}}{\ifmmode \dot{z}\else \.{z}\fi{}}ewski, Kazimierz},
  journal = {Phys. Rev. A},
  volume = {19},
  issue = {1},
  pages = {301--303},
  numpages = {0},
  year = {1979},
  month = {Jan},
  publisher = {American Physical Society},
  doi = {10.1103/PhysRevA.19.301},
  url = {https://link.aps.org/doi/10.1103/PhysRevA.19.301}
}

@article{Bhaseen12,
  title = {Dynamics of nonequilibrium {{Dicke}} models},
  author = {Bhaseen, M. J. and Mayoh, J. and Simons, B. D. and Keeling, J.},
  journal = {Phys. Rev. A},
  volume = {85},
  issue = {1},
  pages = {013817},
  numpages = {25},
  year = {2012},
  month = {Jan},
  publisher = {American Physical Society},
  doi = {10.1103/PhysRevA.85.013817},
  url = {https://link.aps.org/doi/10.1103/PhysRevA.85.013817}
}

@article{Brennecke13,
   title={Real-time observation of fluctuations at the driven-dissipative {{Dicke}} phase transition},
   volume={110},
   ISSN={1091-6490},
   url={http://dx.doi.org/10.1073/pnas.1306993110},
   DOI={10.1073/pnas.1306993110},
   number={29},
   journal={Proceedings of the National Academy of Sciences},
   publisher={National Academy of Sciences},
   author={Brennecke, Ferdinand and Mottl, Rafael and Baumann, Kristian and Landig, Renate and Donner, Tobias and Esslinger, Tilman},
   year={2013},
   month={July},
   pages={11763–11767}
   }

@article{Bolian25,
  title = {Observation of a zero-energy excitation mode in the open {Dicke} model},
  author = {B{\"o}lian, Anton and Kongkhambut, Phatthamon and Georges, Christoph and Jara, Roy D. and Vargas, Jos{\'e} and Klinder, Jens and Cosme, Jayson G. and Ke{\ss{}}ler, Hans and Hemmerich, Andreas},
  journal = {Phys. Rev. Res.},
  volume = {7},
  issue = {3},
  pages = {L032056},
  numpages = {6},
  year = {2025},
  month = {Sep},
  publisher = {American Physical Society},
  doi = {10.1103/4pzy-rchc},
  url = {https://link.aps.org/doi/10.1103/4pzy-rchc}
}

@article{Carollo21,
  title = {Exponentially Accelerated Approach to Stationarity in {Markovian} Open Quantum Systems through the {Mpemba} Effect},
  author = {Carollo, Federico and Lasanta, Antonio and Lesanovsky, Igor},
  journal = {Phys. Rev. Lett.},
  volume = {127},
  issue = {6},
  pages = {060401},
  numpages = {6},
  year = {2021},
  month = {Aug},
  publisher = {American Physical Society},
  doi = {10.1103/PhysRevLett.127.060401},
  url = {https://link.aps.org/doi/10.1103/PhysRevLett.127.060401}
}

@article{Dogra19,
   title={Dissipation-induced structural instability and chiral dynamics in a quantum gas},
   volume={366},
   ISSN={1095-9203},
   url={http://dx.doi.org/10.1126/science.aaw4465},
   DOI={10.1126/science.aaw4465},
   number={6472},
   journal={Science},
   publisher={American Association for the Advancement of Science (AAAS)},
   author={Dogra, Nishant and Landini, Manuele and Kroeger, Katrin and Hruby, Lorenz and Donner, Tobias and Esslinger, Tilman},
   year={2019},
   month=Dec, pages={1496–1499} }

@article{Domokos02,
  title = {Collective Cooling and Self-Organization of Atoms in a Cavity},
  author = {Domokos, Peter and Ritsch, Helmut},
  journal = {Phys. Rev. Lett.},
  volume = {89},
  issue = {25},
  pages = {253003},
  numpages = {4},
  year = {2002},
  month = {Dec},
  publisher = {American Physical Society},
  doi = {10.1103/PhysRevLett.89.253003},
  url = {https://link.aps.org/doi/10.1103/PhysRevLett.89.253003}
}

@article{Dimer07,
  title = {Proposed realization of the {{Dicke}}-model quantum phase transition in an optical cavity {QED} system},
  author = {Dimer, F. and Estienne, B. and Parkins, A. S. and Carmichael, H. J.},
  journal = {Phys. Rev. A},
  volume = {75},
  issue = {1},
  pages = {013804},
  numpages = {14},
  year = {2007},
  month = {Jan},
  publisher = {American Physical Society},
  doi = {10.1103/PhysRevA.75.013804},
  url = {https://link.aps.org/doi/10.1103/PhysRevA.75.013804}
}

@article{Deist22,
  title = {Mid-circuit cavity measurement in a neutral atom array},
  author = {Deist, Emma and Lu, Yue-Hui and Ho, Jacquelyn and Pasha, Mary Kate and Zeiher, Johannes and Yan, Zhenjie and Stamper-Kurn, Dan M.},
  journal = {Phys. Rev. Lett.}, volume = {129}, pages = {203602}, year = {2022},
  doi = {10.1103/PhysRevLett.129.203602}
}

@article{Fiorini24,
	title = {{A Python GPU-accelerated solver for the Gross-Pitaevskii equation and applications to many-body cavity {QED}}},
	pages = {38},
	author = {Fioroni, Lorenzo and Gravina, Luca and Stefaniak, Justyna and Baumgärtner, Alexander and Finger, Fabian and Dreon, Davide and Donner, Tobias},
	journal = {SciPost Phys. Codebases},
	year = {2024},
	publisher = {SciPost},
	doi = {10.21468/SciPostPhysCodeb.38},
	url = {https://scipost.org/10.21468/SciPostPhysCodeb.38}
}

@article{Ferri21,
  title = {Emerging Dissipative Phases in a Superradiant Quantum Gas with Tunable Decay},
  author = {Ferri, Francesco and Rosa-Medina, Rodrigo and Finger, Fabian and Dogra, Nishant and Soriente, Matteo and Zilberberg, Oded and Donner, Tobias and Esslinger, Tilman},
  journal = {Phys. Rev. X},
  volume = {11},
  issue = {4},
  pages = {041046},
  numpages = {20},
  year = {2021},
  month = {Dec},
  publisher = {American Physical Society},
  doi = {10.1103/PhysRevX.11.041046},
  url = {https://link.aps.org/doi/10.1103/PhysRevX.11.041046}
}

@article{Ho25,
  title = {Optomechanical self-organization in a mesoscopic atom array},
  author = {Ho, Jacquelyn and Lu, Yue-Hui and Xiang, Tai and Rusconi, Cosimo C. and Masson, Stuart J. and Asenjo-Garcia, Ana and Yan, Zhenjie and Stamper-Kurn, Dan M.},
  journal = {Nat. Phys.}, year = {2025},
  volume = {21}, pages = {1071},
  doi = {10.1038/s41567-025-02916-7}
}

@article{Ho26,
  title = {Higher symmetry breaking and nonreciprocity in a driven-dissipative {Dicke} model},
  author = {Ho, Jacquelyn and Lu, Yue-Hui and Xiang, Tai and Lee, Tsai-Chen and Yan, Zhenjie and Stamper-Kurn, Dan M.},
  journal = {Phys. Rev. Res.},
  volume = {8},
  issue = {1},
  pages = {013311},
  numpages = {6},
  year = {2026},
  month = {Mar},
  publisher = {American Physical Society},
  doi = {10.1103/5hlh-9sfb},
  url = {https://link.aps.org/doi/10.1103/5hlh-9sfb}
}

@article{Hohenberg77,
  title = {Theory of dynamic critical phenomena},
  author = {Hohenberg, P. C. and Halperin, B. I.},
  journal = {Rev. Mod. Phys.},
  volume = {49},
  issue = {3},
  pages = {435--479},
  numpages = {0},
  year = {1977},
  month = {Jul},
  publisher = {American Physical Society},
  doi = {10.1103/RevModPhys.49.435},
  url = {https://link.aps.org/doi/10.1103/RevModPhys.49.435}
}

@article{Klinder15,
  title = {Observation of a Superradiant {Mott} Insulator in the {{Dicke}}-{Hubbard} Model},
  author = {Klinder, J. and Ke\ss{}ler, H. and Bakhtiari, M. Reza and Thorwart, M. and Hemmerich, A.},
  journal = {Phys. Rev. Lett.},
  volume = {115},
  issue = {23},
  pages = {230403},
  numpages = {5},
  year = {2015},
  month = {Dec},
  publisher = {American Physical Society},
  doi = {10.1103/PhysRevLett.115.230403},
  url = {https://link.aps.org/doi/10.1103/PhysRevLett.115.230403}
}

@article{Kessler14,
  title = {Steering Matter Wave Superradiance with an Ultranarrow-Band Optical Cavity},
  author = {Ke{\ss{}}ler, H. and Klinder, J. and Wolke, M. and Hemmerich, A.},
  journal = {Phys. Rev. Lett.},
  volume = {113},
  issue = {7},
  pages = {070404},
  numpages = {5},
  year = {2014},
  month = {Aug},
  publisher = {American Physical Society},
  doi = {10.1103/PhysRevLett.113.070404},
  url = {https://link.aps.org/doi/10.1103/PhysRevLett.113.070404}
}

@article{Kessler21,
  title = {Observation of a Dissipative Time Crystal},
  author = {Ke{\ss{}}ler, Hans and Kongkhambut, Phatthamon and Georges, Christoph and Mathey, Ludwig and Cosme, Jayson G. and Hemmerich, Andreas},
  journal = {Phys. Rev. Lett.},
  volume = {127},
  issue = {4},
  pages = {043602},
  numpages = {6},
  year = {2021},
  month = {Jul},
  publisher = {American Physical Society},
  doi = {10.1103/PhysRevLett.127.043602},
  url = {https://link.aps.org/doi/10.1103/PhysRevLett.127.043602}
}

@article{Kongkhambut22,
   title={Observation of a continuous time crystal},
   volume={377},
   ISSN={1095-9203},
   url={http://dx.doi.org/10.1126/science.abo3382},
   DOI={10.1126/science.abo3382},
   number={6606},
   journal={Science},
   publisher={American Association for the Advancement of Science (AAAS)},
   author={Kongkhambut, Phatthamon and Skulte, Jim and Mathey, Ludwig and Cosme, Jayson G. and Hemmerich, Andreas and Keßler, Hans},
   year={2022},
   month=Aug, pages={670–673} }

@article{Keeling10,
  title = {Collective Dynamics of {Bose-Einstein} Condensates in Optical Cavities},
  author = {Keeling, J. and Bhaseen, M. J. and Simons, B. D.},
  journal = {Phys. Rev. Lett.},
  volume = {105},
  issue = {4},
  pages = {043001},
  numpages = {4},
  year = {2010},
  month = {Jul},
  publisher = {American Physical Society},
  doi = {10.1103/PhysRevLett.105.043001},
  url = {https://link.aps.org/doi/10.1103/PhysRevLett.105.043001}
}

@article{Kirton18,
   title={Introduction to the {{Dicke}} Model: From Equilibrium to Nonequilibrium, and
                   Vice Versa},
   volume={2},
   pages={1970013},
   ISSN={2511-9044},
   url={http://dx.doi.org/10.1002/qute.201800043},
   DOI={10.1002/qute.201800043},
   number={1-2},
   journal={Advanced Quantum Technologies},
   publisher={Wiley},
   author={Kirton, Peter and Roses, Mor M. and Keeling, Jonathan and Dalla Torre, Emanuele G.},
   year={2018},
   month={Oct}
   }

@article{Klich19,
  title = {{Mpemba} Index and Anomalous Relaxation},
  author = {Klich, Israel and Raz, Oren and Hirschberg, Ori and Vucelja, Marija},
  journal = {Phys. Rev. X},
  volume = {9},
  issue = {2},
  pages = {021060},
  numpages = {17},
  year = {2019},
  month = {Jun},
  publisher = {American Physical Society},
  doi = {10.1103/PhysRevX.9.021060},
  url = {https://link.aps.org/doi/10.1103/PhysRevX.9.021060}
}

@article{Lu17,
   title={Nonequilibrium thermodynamics of the Markovian {Mpemba} effect and its inverse},
   volume={114},
   ISSN={1091-6490},
   url={http://dx.doi.org/10.1073/pnas.1701264114},
   DOI={10.1073/pnas.1701264114},
   number={20},
   journal={Proceedings of the National Academy of Sciences},
   publisher={National Academy of Sciences},
   author={Lu, Zhiyue and Raz, Oren},
   year={2017},
   month=May, pages={5083–5088} }

@article{Landig15,
   title={Measuring the dynamic structure factor of a quantum gas undergoing a structural phase transition},
   volume={6},
   ISSN={2041-1723},
   url={http://dx.doi.org/10.1038/ncomms8046},
   DOI={10.1038/ncomms8046},
   number={1},
   journal={Nature Communications},
   publisher={Springer Science and Business Media LLC},
   author={Landig, Renate and Brennecke, Ferdinand and Mottl, Rafael and Donner, Tobias and Esslinger, Tilman},
   year={2015},
   month=May }

@article{Longhi26,
title = {{Pontus–Mpemba effect in cavity quantum electrodynamics}},
journal = {Physica A: Statistical Mechanics and its Applications},
volume = {695},
pages = {131640},
year = {2026},
issn = {0378-4371},
doi = {https://doi.org/10.1016/j.physa.2026.131640},
url = {https://www.sciencedirect.com/science/article/pii/S0378437126003766},
author = {Stefano Longhi}
}

@article{Mottl12,
   title={Roton-Type Mode Softening in a Quantum Gas with Cavity-Mediated Long-Range Interactions},
   volume={336},
   ISSN={1095-9203},
   url={http://dx.doi.org/10.1126/science.1220314},
   DOI={10.1126/science.1220314},
   number={6088},
   journal={Science},
   publisher={American Association for the Advancement of Science (AAAS)},
   author={Mottl, R. and Brennecke, F. and Baumann, K. and Landig, R. and Donner, T. and Esslinger, T.},
   year={2012},
   month=June, pages={1570–1573} }

@article{Mivehvar21,
author = {Farokh Mivehvar and Francesco Piazza and Tobias Donner and Helmut Ritsch},
title = {Cavity {QED} with quantum gases: new paradigms in many-body physics},
journal = {Advances in Physics},
volume = {70},
number = {1},
pages = {1--153},
year = {2021},
publisher = {Taylor \& Francis},
doi = {10.1080/00018732.2021.1969727},
URL = {https://doi.org/10.1080/00018732.2021.1969727}
}

@article{Nava25,
  title = {{Pontus}-{Mpemba} Effects},
  author = {Nava, Andrea and Egger, Reinhold},
  journal = {Phys. Rev. Lett.},
  volume = {135},
  issue = {14},
  pages = {140404},
  numpages = {8},
  year = {2025},
  month = {Oct},
  publisher = {American Physical Society},
  doi = {10.1103/hhgj-89gj},
  url = {https://link.aps.org/doi/10.1103/hhgj-89gj}
}

@article{Nava25_2,
   title={Speeding up {Pontus}-{Mpemba} effects via dynamical phase transitions},
   volume={7},
   pages = {043332},
   ISSN={2643-1564},
   url={http://dx.doi.org/10.1103/tw8v-fzcc},
   DOI={10.1103/tw8v-fzcc},
   number={4},
   journal={Physical Review Research},
   publisher={American Physical Society (APS)},
   author={Nava, Andrea and Egger, Reinhold and Dey, Bidyut and Giuliano, Domenico},
   year={2025},
   month=Dec }

@article{Nava19,
  title = {Lindblad dissipative dynamics in the presence of phase coexistence},
  author = {Nava, Andrea and Fabrizio, Michele},
  journal = {Phys. Rev. B},
  volume = {100},
  issue = {12},
  pages = {125102},
  numpages = {7},
  year = {2019},
  month = {Sep},
  publisher = {American Physical Society},
  doi = {10.1103/PhysRevB.100.125102},
  url = {https://link.aps.org/doi/10.1103/PhysRevB.100.125102}
}

@article{Ritsch13,
  title = {Cold atoms in cavity-generated dynamical optical potentials},
  author = {Ritsch, Helmut and Domokos, Peter and Brennecke, Ferdinand and Esslinger, Tilman},
  journal = {Rev. Mod. Phys.},
  volume = {85},
  issue = {2},
  pages = {553--601},
  numpages = {0},
  year = {2013},
  month = {Apr},
  publisher = {American Physical Society},
  doi = {10.1103/RevModPhys.85.553},
  url = {https://link.aps.org/doi/10.1103/RevModPhys.85.553}
}

@article{Rzazewski75,
  title = {Phase Transitions, Two-Level Atoms, and the ${A}^{2}$ Term},
  author = {Rza{\ifmmode \dot{z}\else \.{z}\fi{}}ewski, K. and W{\'o}dkiewicz, K. and {\ifmmode \dot{Z}\else \.{Z}\fi{}}akowicz, W.},
  journal = {Phys. Rev. Lett.},
  volume = {35},
  issue = {7},
  pages = {432--434},
  numpages = {0},
  year = {1975},
  month = {Aug},
  publisher = {American Physical Society},
  doi = {10.1103/PhysRevLett.35.432},
  url = {https://link.aps.org/doi/10.1103/PhysRevLett.35.432}
}

@article{Hepp73,
title = {On the superradiant phase transition for molecules in a quantized radiation field: the {{Dicke}} maser model},
journal = {Annals of Physics},
volume = {76},
number = {2},
pages = {360-404},
year = {1973},
issn = {0003-4916},
doi = {https://doi.org/10.1016/0003-4916(73)90039-0},
url = {https://www.sciencedirect.com/science/article/pii/0003491673900390},
author = {Klaus Hepp and Elliott H Lieb}
}

@article{Wang73,
  title = {Phase Transition in the {{Dicke}} Model of Superradiance},
  author = {Wang, Y. K. and Hioe, F. T.},
  journal = {Phys. Rev. A},
  volume = {7},
  issue = {3},
  pages = {831--836},
  numpages = {0},
  year = {1973},
  month = {Mar},
  publisher = {American Physical Society},
  doi = {10.1103/PhysRevA.7.831},
  url = {https://link.aps.org/doi/10.1103/PhysRevA.7.831}
}

@article{Yu26,
  title = {Quantum {Pontus-Mpemba} effects in real- and imaginary-time dynamics},
  author = {Yu, Hui and Hu, Jiangping and Zhang, Shi-Xin},
  journal = {Phys. Rev. B},
  volume = {113},
  issue = {13},
  pages = {134304},
  numpages = {10},
  year = {2026},
  month = {Apr},
  publisher = {American Physical Society},
  doi = {10.1103/4tgf-9hmc},
  url = {https://link.aps.org/doi/10.1103/4tgf-9hmc}
}

@article{Yan23,
  title = {Super-radiant and sub-radiant cavity scattering by atom arrays},
  author = {Yan, Zhenjie and Ho, Jacquelyn and Lu, Yue-Hui and Masson, Stuart J. and Asenjo-Garcia, Ana and Stamper-Kurn, Dan M.},
  journal = {Phys. Rev. Lett.}, volume = {131}, pages = {253603}, year = {2023},
  doi = {10.1103/PhysRevLett.131.253603}
}

@book{breuer2002,
	Author = {Breuer, H. P. and Petruccione, F.},
	Howpublished = {Paperback},
	Publisher = {Oxford University Press, Oxford},
	Title = {The Theory of Open Quantum Systems},
	Year = {2002}
}

@book{rivas2012,
	Author = {Rivas, \'{A}ngel and Huelga, Susana F.},
	Howpublished = {Paperback},
	Publisher = {SpringerBriefs in Physics, Springer, Spain},
	Title = {Open Quantum Systems: An Introduction},
	Year = {2012}
}

@book{nielsen2010,
  title={Quantum computation and quantum information},
  author={Nielsen, Michael A and Chuang, Isaac L},
  year={2010},
  publisher={{Cambridge University Press}}
}

@article{summerPrx_2026,
  title = {Resource-Theoretical Unification of {Mpemba} Effects: Classical and Quantum},
  author = {Summer, Alessandro and Moroder, Mattia and Bettmann, Laetitia P. and Turkeshi, Xhek and Marvian, Iman and Goold, John},
  journal = {Phys. Rev. X},
  volume = {16},
  issue = {1},
  pages = {011065},
  numpages = {27},
  year = {2026},
  month = {Mar},
  publisher = {American Physical Society},
  doi = {10.1103/rbt4-psfd},
  url = {https://link.aps.org/doi/10.1103/rbt4-psfd}
}

@article{moroder_prl_2024,
  title = {Thermodynamics of the Quantum {Mpemba} Effect},
  author = {Moroder, Mattia and Culhane, Ois{\'{\i}}n and Zawadzki, Krissia and Goold, John},
  journal = {Phys. Rev. Lett.},
  volume = {133},
  issue = {14},
  pages = {140404},
  numpages = {6},
  year = {2024},
  month = {Oct},
  publisher = {American Physical Society},
  doi = {10.1103/PhysRevLett.133.140404},
  url = {https://link.aps.org/doi/10.1103/PhysRevLett.133.140404}
}

@article{westhoff_pra_2025,
  title = {Fast and direct preparation of a genuine lattice {Bose}-{Einstein} condensate via the quantum {Mpemba} effect},
  author = {Westhoff, Philipp and Paeckel, Sebastian and Moroder, Mattia},
  journal = {Phys. Rev. A},
  volume = {112},
  issue = {6},
  pages = {L061304},
  numpages = {6},
  year = {2025},
  month = {Dec},
  publisher = {American Physical Society},
  doi = {10.1103/nm4b-9w5c},
  url = {https://link.aps.org/doi/10.1103/nm4b-9w5c}
}

@article{Lejeune2026,
  title = {Accelerating qubit reset through the {Mpemba} effect},
  volume = {59},
  ISSN = {1751-8121},
  url = {http://dx.doi.org/10.1088/1751-8121/ae7b8e},
  DOI = {10.1088/1751-8121/ae7b8e},
  number = {26},
  journal = {Journal of Physics A: Mathematical and Theoretical},
  publisher = {IOP Publishing},
  author = {Lejeune,  Théo and Papič,  Miha and Goold,  John and Binder,  Felix C and Damanet,  Fran\c{c}ois and Moroder,  Mattia},
  year = {2026},
  month = {July},
  pages = {265303}
}

@article{Moroder2026,
  title = {Digitally optimized initializations for fast thermodynamic computing},
  volume = {3},
  pages = {57},
  ISSN = {3004-8672},
  url = {http://dx.doi.org/10.1038/s44335-026-00103-2},
  DOI = {10.1038/s44335-026-00103-2},
  number = {1},
  journal = {npj Unconventional Computing},
  publisher = {Springer Science and Business Media LLC},
  author = {Moroder,  Mattia and Binder,  Felix C. and Goold,  John},
  year = {2026},
  month = {Nov} 
}

@article{Medina2024,
  title = {Anomalous Discharging of Quantum Batteries: The Ergotropic {Mpemba} Effect},
  author = {Medina, Ivan and Culhane, Ois\'{\i}n and Binder, Felix C. and Landi, Gabriel T. and Goold, John},
  journal = {Phys. Rev. Lett.},
  volume = {134},
  issue = {22},
  pages = {220402},
  numpages = {6},
  year = {2025},
  month = {Jun},
  publisher = {American Physical Society},
  doi = {10.1103/PhysRevLett.134.220402},
  url = {https://link.aps.org/doi/10.1103/PhysRevLett.134.220402}
}

@article{Chattopadhyay_prl_2026,
  title = {Anomaly to resource: The {Mpemba} effect in quantum thermometry},
  author = {Chattopadhyay, Pritam and Santos, Jonas F. G. and Misra, Avijit},
  journal = {Phys. Rev. Lett.},
  pages = {},
  year = {2026},
  month = {Nov},
  publisher = {American Physical Society},
  doi = {10.1103/z3ps-zdfy},
  url = {https://link.aps.org/doi/10.1103/z3ps-zdfy}
}

@article{Sapui2026,
  title = {Ergotropic {Mpemba} crossings in finite-dimensional quantum batteries},
  volume = {11},
  ISSN = {2058-9565},
  url = {http://dx.doi.org/10.1088/2058-9565/ae9181},
  DOI = {10.1088/2058-9565/ae9181},
  number = {4},
  journal = {Quantum Science and Technology},
  publisher = {IOP Publishing},
  author = {Sapui,  Triyas and Konar,  Tanoy Kanti and Sen (De),  Aditi},
  year = {2026},
  month = {Aug},
  pages = {045004}
}

@article{mondal_pra_2026,
  title = {{Mpemba} effect in self-contained quantum refrigerators: Accelerated cooling},
  author = {Mondal, Sayan and Sen, Ujjwal},
  journal = {Phys. Rev. A},
  volume = {113},
  issue = {2},
  pages = {022211},
  numpages = {12},
  year = {2026},
  month = {Feb},
  publisher = {American Physical Society},
  doi = {10.1103/8fp4-15mq},
  url = {https://link.aps.org/doi/10.1103/8fp4-15mq}
}

@article{Peluso2026,
  title = {Optimal speed-up of multi-step {Pontus}–{Mpemba} protocols},
  volume = {59},
  ISSN = {1751-8121},
  url = {http://dx.doi.org/10.1088/1751-8121/ae66bc},
  DOI = {10.1088/1751-8121/ae66bc},
  number = {18},
  journal = {Journal of Physics A: Mathematical and Theoretical},
  publisher = {IOP Publishing},
  author = {Peluso,  Marco and Egger,  Reinhold and Nava,  Andrea},
  year = {2026},
  month = {May},
  pages = {185001}
}

@article{Gyamfi2020,
  title = {Fundamentals of quantum mechanics in {Liouville} space},
  volume = {41},
  ISSN = {1361-6404},
  url = {http://dx.doi.org/10.1088/1361-6404/ab9fdd},
  DOI = {10.1088/1361-6404/ab9fdd},
  number = {6},
  journal = {European Journal of Physics},
  publisher = {IOP Publishing},
  author = {Gyamfi,  Jerryman A},
  year = {2020},
  month = {Oct},
  pages = {063002}
}

@article{chatterjee_prl_2023,
  title = {Quantum {Mpemba} Effect in a Quantum Dot with Reservoirs},
  author = {Chatterjee, Amit Kumar and Takada, Satoshi and Hayakawa, Hisao},
  journal = {Phys. Rev. Lett.},
  volume = {131},
  issue = {8},
  pages = {080402},
  numpages = {6},
  year = {2023},
  month = {Aug},
  publisher = {American Physical Society},
  doi = {10.1103/PhysRevLett.131.080402},
  url = {https://link.aps.org/doi/10.1103/PhysRevLett.131.080402}
}

@article{chatterjee_pra_2024,
  title = {Multiple quantum {Mpemba} effect: Exceptional points and oscillations},
  author = {Chatterjee, Amit Kumar and Takada, Satoshi and Hayakawa, Hisao},
  journal = {Phys. Rev. A},
  volume = {110},
  issue = {2},
  pages = {022213},
  numpages = {21},
  year = {2024},
  month = {Aug},
  publisher = {American Physical Society},
  doi = {10.1103/PhysRevA.110.022213},
  url = {https://link.aps.org/doi/10.1103/PhysRevA.110.022213}
}

@article{landi_rmp_2022,
  title = {Nonequilibrium boundary-driven quantum systems: Models, methods, and properties},
  author = {Landi, Gabriel T. and Poletti, Dario and Schaller, Gernot},
  journal = {Rev. Mod. Phys.},
  volume = {94},
  issue = {4},
  pages = {045006},
  numpages = {58},
  year = {2022},
  month = {Dec},
  publisher = {American Physical Society},
  doi = {10.1103/RevModPhys.94.045006},
  url = {https://link.aps.org/doi/10.1103/RevModPhys.94.045006}
}

@article{DeSantis26,
  title = {Realization of a Cavity-Coupled {R}ydberg Array},
  author = {De Santis, Jacopo and Dura-Kov{\'a}cs, Bal{\'a}zs and {\"O}nc{\"u}, Mehmet and Bouscal, Adrien and Vasileiadis, Dimitrios and Zeiher, Johannes},
  journal = {Phys. Rev. X},
  volume = {16},
  issue = {4},
  pages = {041039},
  numpages = {9},
  year = {2026},
  month = {Nov},
  publisher = {American Physical Society},
  doi = {10.1103/jgdt-d61y},
  url = {https://link.aps.org/doi/10.1103/jgdt-d61y}
}

@misc{Xiang26,
      title={A {Rydberg} atom array coupled to a high-cooperativity optical cavity}, 
      author={Tai Xiang and Yue-Hui Lu and Tsai-Chen Lee and Jacquelyn Ho and Michael Lan and Zhenjie Yan and Harry Levine and Nathaniel B. Vilas and Dan M. Stamper-Kurn},
      year={2026},
      eprint={2610.20889},
      archivePrefix={arXiv},
      primaryClass={physics.atom-ph},
      url={https://arxiv.org/abs/2610.20889}, 
}

@misc{Roschinski2026,
      title={Programmable cavity {QED} with a fiber-integrated atomic array}, 
      author={Stephan Roschinski and Johannes Schabbauer and Franz von Silva-Tarouca and Marvin Holten and Damien Bloch and Julian Léonard},
      year={2026},
      eprint={2608.20291},
      archivePrefix={arXiv},
      primaryClass={quant-ph},
      url={https://arxiv.org/abs/2608.20291}, 
}

@article{Mpemba69,
doi = {10.1088/0031-9120/4/3/312},
url = {https://doi.org/10.1088/0031-9120/4/3/312},
year = {1969},
month = {may},
publisher = {},
volume = {4},
number = {3},
pages = {172},
author = {E B Mpemba and D G Osborne},
title = {Cool?},
journal = {Physics Education}
}
\end{document}